\documentclass[11pt]{article}
\usepackage[a4paper,margin=2.6cm]{geometry}
\usepackage{amsmath,amssymb,amsthm}
\usepackage{booktabs}
\usepackage{graphicx}
\usepackage{hyperref}
\newtheorem{theorem}{Theorem}
\newtheorem{lemma}[theorem]{Lemma}
\newtheorem{corollary}[theorem]{Corollary}
\newtheorem{observation}[theorem]{Observation}

\title{The Knowledge Recognition Algorithm as a Width-Bounded
Resolution System}
\author{Dmitry V. Alexandrov\\
HSE University, Moscow, Russia\\
\texttt{dvalexandrov@hse.ru}}
\date{December 2026}

\begin{document}
\maketitle

\begin{abstract}
The Knowledge Recognition Algorithm (KRA~\cite{KRA}) claims a
polynomial-time decision procedure for 3-SAT.
We formalize its mathematical core in the Rocq prover~\cite{Rocq25}.
Our analysis yields three findings.  First, the nine ``rejection
rules'' are exactly resolution over clauses of width $\le 4$, plus
weakening.  Second, the procedure is sound and polynomial: every
\textsc{Unsat} answer certifies unsatisfiability, and the runtime is
polynomial in the input size.  Third, the procedure is incomplete: on
the Tseitin contradiction over $K_{3,3}$ it answers \textsc{Sat}.  The
formula's resolution width exceeds the cap, so no amount of extra
computation can repair the verdict.  All results are machine-checked with no admitted
lemmas; the complete artefact is publicly available and every figure and
table is regenerated from committed scripts.  Beyond the case study,
the development contributes a reusable technique: machine-checked
width lower bounds by computable fixpoints.
\end{abstract}


\section{Introduction}

Claims of polynomial-time procedures for NP-complete problems appear
periodically in the literature and attract attention far beyond the
proof-assistant community.  Peer review alone cannot settle them.  Such claims are typically
stated in an informal meta-language, and testing a few instances does
not distinguish an incomplete procedure from a complete one.  This article is a case study in how such a claim should
be settled: by formalising the proposal in a proof assistant and
proving --- and, where necessary, disproving --- its central statements
under definitions the proposal itself can accept.  Throughout, the
tone is analytical: the claims are settled by proofs, not by
counterargument.

\paragraph{Problem statement.}  The Knowledge Recognition Algorithm
(KRA) of Han~\cite{KRA} claims to decide 3-SAT in polynomial time by
propagating ``rejected cubes'' under nine rejection rules.  Two claims
are at stake: (i)~the procedure is complete (it answers \textsc{Unsat}
exactly on unsatisfiable formulas), and (ii)~it is polynomial.  The
question is what mathematical object the proposal defines, and whether
that object can decide 3-SAT.

\paragraph{Contributions.}  This article makes the following
contributions.
\begin{enumerate}
\item The nine rejection rules are shown to be exactly resolution over
clauses of width at most four, plus weakening
(Observation~\ref{obs:id}); the informal rule system thus has a
standard, fully defined semantics.
\item Soundness and polynomiality of the procedure are proved
(Theorems~A and~C): every \textsc{Unsat} verdict certifies
unsatisfiability, and the runtime is polynomial in the input size.
\item Incompleteness is proved by counterexample (Theorem~B): the
Tseitin contradiction over $K_{3,3}$ is unsatisfiable, yet the
procedure answers \textsc{Sat}.
\item The incompleteness is shown to be inherent to the width cap,
not an artefact of tuning (Theorem~D): the resolution width of
$K_{3,3}$ is at least five, established by a machine-checked
computable-fixpoint argument.
\item A proved-correct linear checker certifies explicit resolution
refutations independently of the closure machinery; a family study
separates correct from incorrect verdicts on Tseitin and pigeonhole
formulas.
\item The complete artefact compiles with no admitted lemmas and
regenerates every number and figure in this article.
\end{enumerate}

\paragraph{Methodological contributions.}  Three techniques used in
the formalisation are reusable beyond this case study.
(1)~Machine-checked width lower bounds by computable fixpoints:
instead of formalising classical width theory, one computes the
bounded-width fixpoint of the closure and proves that the closure is
complete for the calculus; any refutation under the cap must land
inside it (Appendix~A).  (2)~A layered certificate dictionary: raw
derivability, machine derivability and a cube-level reading of
rejection are tied by equivalences, so that an inconvenient classical
theorem (completeness of tautology-pruned resolution) is never
needed --- the objects are defined to make the hard step
unnecessary.  (3)~A frozen-closure criterion: verifying that a single
sweep adds nothing proves that the verdict is fuel-independent.

\paragraph{Roadmap.}  Section~\ref{sec:prelim} introduces the
proposal and its calculus.  Section~\ref{sec:related} discusses
related work.  Section~\ref{sec:results} states the main results.
Sections~\ref{sec:impl} and~\ref{sec:eval} describe the
implementation and the evaluation on formula families.
Section~\ref{sec:discussion} discusses scope and compares the
approach with existing ones.  Section~\ref{sec:concl} concludes.  Appendices~A and~B carry the full proofs and the artefact map.

\section{Preliminaries: the proposal and its calculus}\label{sec:prelim}

The KRA proposal~\cite{KRA} manipulates rejected cubes.  A cube $K$
is a conjunction of literals; its width is the number of literals,
here at most $4$.  The cube $K$ is rejected by a CNF $F$ when no
satisfying assignment of $F$ satisfies $K$.  If a rejected cube is read as the
clause $\overline K$, rejection becomes entailment.  Under this
reading, the nine rules of KRA become plain
resolution~\cite{Robinson65} and weakening:

\begin{observation}\label{obs:id}
Seven of the nine rules are instances of resolution (from $C_1 \cup \{l\}$
and $C_2 \cup \{\bar l\}$ derive $C_1 \cup C_2$; the paper writes the
resolvents with duplicated literals, eliminated by pointwise-equality of
cubes); the remaining two are weakening.  The rule system is thus resolution over clauses of width
$\le \mathit{cap} = 4$ starting from the input clauses; the cap is the
proposal's own parameter, fixed at $4$ by the original text.
\end{observation}

Classical proof complexity predicts failure, and such formulas exist
at a remarkably small size: $24$ clauses over $9$ variables (the
$K_{3,3}$ instance of Theorem~B).  The relevant theory is surveyed in
Section~\ref{sec:related}.

\medskip
\noindent\textbf{Notation.}
A literal is $\mathit{Pos}\,v$ or $\mathit{Neg}\,v$ for a variable
$v<n$; $\bar l$ denotes the complement.  A clause is a finite
disjunction and a cube a finite conjunction of literals (both
represented as literal lists); the width of a clause is its length.
Canonical form sorts and dedups a clause; it is idempotent, and two
clauses with the same literal sets have the same canonical form.  An
assignment $a$ \emph{satisfies} $F$ (\textsc{sat}) when every clause
contains a true literal; a cube $K$ is \emph{rejected} by $F$ when no
satisfying assignment satisfies $K$.  $\mathbf{D}\vdash C$ denotes
derivability in the resolution system with the input, resolution and
weakening rules; $\mathbf{D}\vdash[\,]$ means $F$ is refuted.

\section{Related work}\label{sec:related}

\paragraph{Resolution and proof complexity.}  Resolution was
introduced as a machine-oriented calculus by Robinson~\cite{Robinson65};
the framework of propositional proof complexity was laid out by Cook
and Reckhow~\cite{CookReckhow79}.  Its exponential lower bounds go
back to Tseitin~\cite{Tseitin68} and Haken~\cite{Haken85}.  The width--size framework of
Ben-Sasson and Wigderson~\cite{BSW99} explains such bounds through
resolution width.  Non-automatizability results~\cite{AR01} show that
width-obstructed formulas cannot be circumvented by general-purpose
search; for the modern SAT-solving context we refer to the Handbook
of Satisfiability~\cite{Biere21}.  The present article is an instance of this theory turned into
a verification tool: the KRA rule system is a width-4 resolution
system in disguise (Section~\ref{sec:prelim}), and Theorem~D is a
machine-checked instance of a width lower bound obtained by direct
computation of the bounded-width fixpoint.

\paragraph{Verified checking of SAT tooling.}  Modern pipelines
certify SAT-solver output by checking proof logs.  The Swansea line
of work verifies RUP proof checking in Coq/Rocq and
Agda~\cite{Bryant25}.
That approach checks certificates produced by an external, unverified
solver; the checker developed here certifies refutations produced
entirely inside one proof assistant, without external tools, and the
certificate itself is an explicit resolution derivation.

\paragraph{Verified filters for structured fragments.}  Romanov's
combinatorial models~\cite{Romanov11} motivated a verified polynomial
filter for sliding-window 3-CNF with certified RUP
checking~\cite{Alexandrov26}.  That work develops a positive tool for a restricted fragment.  The
present article studies a claimed \emph{general} procedure and shows
it cannot be one.  Its width-capped closure machinery is deliberately
reusable beyond the KRA setting.  The two lines are complementary: a bounded-width
prefilter of the kind formalised here could serve as a certified
front end in such pipelines.

\section{Main results}\label{sec:results}

The Rocq development follows the four layers of
Section~\ref{sec:prelim} --- kernel, rule dictionary, executable
closure with the verdict function
$\mathtt{kra} : \mathrm{CNF} \to \mathbb{N}^3 \to
\{\mathrm{Sat},\mathrm{Unsat}\}$, and a proved-correct linear
checker (Section~\ref{sec:impl} describes the implementation).

\begin{theorem}[A]
$\mathtt{kra}\,F\,\mathit{cap}\,\mathit{fuel}\,n = \mathrm{Unsat}$
implies $F$ is unsatisfiable.
\end{theorem}

\begin{theorem}[C]
If every input literal has variable $< n$, the closure fits in the
universe of clauses of width $\le \mathit{cap} + w_{\max}(F)$ over $n$
variables: for fixed
$\mathit{cap}$ and input widths the procedure terminates in polynomial
time.  Input clauses may be wider than $\mathit{cap}$; they enter the
closure unchanged.  Each sweep performs polynomially many resolution
steps --- one per pair of present clauses with a shared pivot --- so
the total runtime is polynomial in the input size.
\end{theorem}

\begin{theorem}[B]
$\neg\,\mathrm{sat}(K_{3,3})$ and
$\mathtt{kra}\,K_{3,3}\,4\,200\,9 = \mathrm{Sat}$.
\end{theorem}

\begin{corollary}[raw refutations are honored]
If $F$ has a resolution refutation whose raw resolvents
$(C_1\setminus\{l\})\cup(C_2\setminus\{\bar l\})$
all have width $\le\mathit{cap}$ and are non-tautological, then for
every $n > 0$ such that all input variables of $F$ are $< n$, there is
fuel with
$\mathtt{kra}\,F\,\mathit{cap}\,\mathit{fuel}\,n = \mathrm{Unsat}$
(the bounds $0<n$ and variables $<n$ ensure that the triple
enumeration behind the verdict is non-empty and closed; proof in
Appendix~\ref{app:proofs}).
\end{corollary}

Theorem~B is the refutation of KRA's completeness claim.
Unsatisfiability of $K_{3,3}$ is certified by an explicit 235-step
resolution refutation, checked by the proved-correct checker.  The
\textsc{Sat} verdict is a direct computation: the closure grows to
$384$ clauses and covers no triple, i.e.\ no triple's eight sign
patterns are all subsumed by closure clauses.  The refutation
involves clauses of width up to $6$; the cap hides them from the
closure.

\begin{theorem}[D]
$K_{3,3}$ admits no tautology-free resolution refutation of width
$\le 4$: the resolution width of
$K_{3,3}$ is at least $5$, above the proposal's cap.
\end{theorem}

\begin{figure}[h]
\centering
\includegraphics[width=0.62\textwidth]{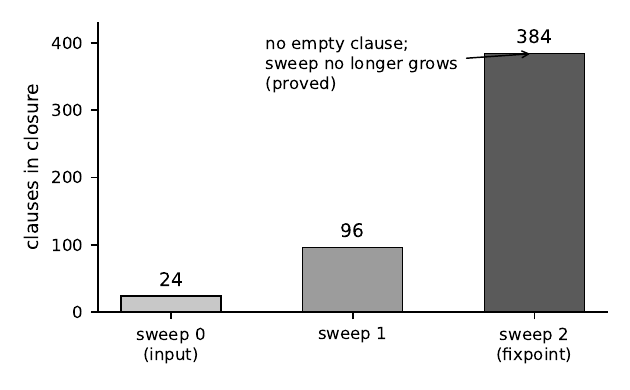}
\caption{Growth of the width-4 closure of $K_{3,3}$: the input's $24$
clauses grow to a $384$-clause fixpoint in two sweeps.  The fixpoint
contains no empty clause and is provably stable, so no fuel can
change the \textsc{Sat} verdict (Theorem~D).}
\label{fig:closure}
\end{figure}

The failure is thus inherent to the cap, not an artefact of sweep
order or fuel.  The width-4 fixpoint closure of $K_{3,3}$ stabilizes
after two sweeps (complete passes of the resolution step) at $384$
clauses and contains no empty clause; this is a verified computation,
illustrated by Figure~\ref{fig:closure}.
Every tautology-free raw refutation of width $\le 4$ would land in
that closure (Appendix~\ref{app:proofs}).

% Data (Compute-verified): input 24 (K33.v); sweep 1 = 96, sweep 2 = 384
% (vm_compute probes); fixpoint proved by K33_step_le (LowBound.v).
% Regenerate with: python3 tools/closure_fig.py
  The bound is stated for tautology-free
refutations, the standard resolution refinement; we also verify
formally that the parents of the empty resolvent are never tautological,
while the classical pruning of
tautological resolvents in arbitrary refutations is the completeness
theorem of resolution and is left unformalized.

\section{Implementation}\label{sec:impl}

The artefact comprises 14 Rocq modules, about 3{,}200 lines in
total.  They are organised as follows.  A small kernel covers
literals, clauses, cubes, semantics and canonical forms.  The proved
rule dictionary and the executable width-capped closure implement the
verdict function
$\mathtt{kra}:\mathrm{CNF}\to\mathbb{N}^3\to
\{\mathrm{Sat},\mathrm{Unsat}\}$.  A universe module carries the
polynomiality bound.  Further modules define the family instances and
a proved-correct linear checker for explicit resolution refutations;
the checker's runtime is linear in the length of the listed
refutation.  \texttt{make} compiles
everything (Rocq $\ge$ 9.0, about four minutes); \texttt{make check}
re-verifies that the seven headline theorems are \emph{Closed under
the global context} (no axioms, no \texttt{Admitted}).
Appendix~\ref{app:artefact} maps each module onto the presentation;
Appendix~\ref{app:proofs} carries the full proofs.

\subsection{Lessons learned}

Three Rocq-specific practices were essential.
(1)~\emph{Small-fuel discipline.}  Computations inside proofs are
rechecked by the kernel at \texttt{Qed}; a closure computation with
large fuel takes minutes there, even when the virtual machine
evaluates it instantly.  All closure computations therefore use
minimal fuel, and fuel-independence is \emph{proved} (via
monotonicity and the frozen-closure criterion) rather than computed.
(2)~\emph{Layering to avoid classical theorems.}  Formalising the
classical completeness theorem for tautology-pruned resolution is a
major undertaking; defining raw derivability so that only
non-tautological steps are admitted makes that theorem unnecessary
for the results at hand.  Where a classical result is expensive,
restructure the definitions, not the proof.
(3)~\emph{Certificates as first-class data.}  The refutation checker
is an ordinary Boolean function on explicit derivation lists, proved
sound once and reused for every instance; no instance-specific
reasoning is needed to accept a certificate.
(4)~\emph{Extraction discipline.}  The checker and the machine extract
to OCaml with the natural numbers mapped to integers.  A top-level
definition without arguments is evaluated at module initialisation,
and successor-encoded naturals overflow the stack under eager
evaluation even when the value is tiny in binary encoding.  Extracted
computations therefore take a unit argument so that initialisation
does no work, and the smoke tests are functions invoked by the build.

\section{Evaluation on formula families}\label{sec:eval}

The evaluation is a family study; Table~\ref{tab:families}
summarises the results.  Each instance is small enough for exhaustive
treatment.  Every number is computed inside the prover at
compile time, so no measurement is subject to timing noise or
environmental variation.

All numbers below are computed and verified inside the prover at
compile time.

\begin{table}[h]
\caption{The evaluation family: clause counts, closure sizes and
verdicts (all computed inside the prover).}\label{tab:families}
\centering
\begin{tabular*}{\textwidth}{@{\extracolsep{\fill}}lrrl}
\toprule
Formula & Clauses & Closure & KRA verdict \\
\midrule
Tseitin $K_{2,2}$ & 8 & --- & \textbf{Unsat} at cap 3 (control) \\
Tseitin $K_{3,3}$ & 24 & 384 (cap 4) & Sat at cap 4 \\
Tseitin $K_{3,4}$ & 40 & 40 $=$ input (cap 4) & Sat at cap 4 \\
Tseitin $K_{4,4}$ & 64 & 64 $=$ input (cap 4) & Sat at cap 4 \\
PHP(3,2), pairwise & 9 & 73 (cap 2) & \textbf{Unsat} at cap 2 \\
PHP(3,2), n-ary & 5 & 103 (cap 4) & Sat at caps 3--6 \\
\bottomrule
\end{tabular*}
\end{table}

Two failure modes on the Tseitin family (all instances are produced
by the structure-preserving Tseitin
transformation~\cite{Plaisted86}).  The first is proved, not just
observed: for $K_{3,4}$ and $K_{4,4}$ the width-4 filtered resolvent set
of the input is \emph{empty} (verified by computation; the
frozen-closure criterion is proved in Appendix~\ref{app:proofs}), so
the closure provably equals the input
and the \textsc{Sat} verdicts cannot change with more fuel.  The second,
on $K_{3,3}$, is that the closure grows and still misses.  Beyond the
Tseitin family, on
PHP(3,2) the procedure correctly separates the two standard CNF
encodings of the pigeonhole principle~\cite{Sinz05}.  The pairwise encoding is unsatisfiable; it gets an
\textsc{Unsat} certificate (Theorem~A makes each \textsc{Unsat}
verdict a certificate, so no separate refutation format is needed).
The common n-ary encoding forbids only all-three-pigeons-in-one-hole;
it is satisfiable, witnessed formally, and correctly yields
\textsc{Sat} at every cap, with the closure at its fixpoint.

All instances, the generation scripts behind every figure and table,
and the full source are publicly available at
\url{https://gitlab.com/dmalex/kra3sat} and archived on Zenodo under
DOI 10.5281/zenodo.25099845~\cite{Artifact26}.  Any reader can reproduce
every verdict by \texttt{make check} alone.

Beyond the hand-verified instances, we measured the cap-4 prefilter on
uniform random 3-SAT of the uf20-91 class ($n=20$, $m=91$, ratio 4.3;
320 generated instances, fixed seed): \textbf{none of the 320} was
refuted at cap 4 within a 120-second budget per instance, placing an
exact 95\% upper bound of $0.94\%$ on the refutable fraction of this
class at cap 4 (within the budget).  The budget-relative formulation
is deliberate: the per-instance logs record the budget breach only,
and the deterministic closure-size trajectories of the timed-out
instances are reproducible from the artefact.  The outcome is the
expected one --- near the satisfiability threshold, random formulas
require resolution refutations of exponential size~\cite{CS88}, and
hence, by the width--size relation~\cite{BSW99}, of width linear in
the number of variables --- and it quantifies the boundary of
applicability from below: the prefilter is not a random-formula
engine, it is a certified filter for structured instances of small
width.  The parameterised family version of Theorem~D remains future
work.

\section{Discussion}\label{sec:discussion}

The KRA meta-language (``COVA principle'', ``mirrored languages'',
$\mathit{Range} = \mathit{Domain} = 8n^3$) is not assigned a precise
mathematical semantics in the original text; it is not formalized
here.  The polynomial-time claim is refuted by Theorems B and C
together: the procedure terminates, so its \textsc{Sat} answers are
final.

On the formalization side, the dictionary between raw and canonical
machine derivability is an equivalence within the width bound, so
every raw refutation within the cap makes the procedure answer
\textsc{Unsat} (Appendix~\ref{app:proofs}, A.6).

Compared with informal refutations of polynomial-time claims, the
approach here replaces argument by machine check.  The definitions
are fixed in the prover, and the counterexample is a finite object.
The inherent nature of the failure (Theorem~D) is a proved statement,
not an empirical observation.  Compared with CDCL-plus-RUP
pipelines~\cite{Bryant25}, the certificates are produced and checked
within one verified ecosystem, at the price of completeness: the
closure is a width-capped prefilter, powerful on the (many) formulas
of width $\le4$ and provably silent on some unsatisfiable ones, as
Theorem~D demonstrates.  The main limitation is therefore also the
main contribution: the exact boundary of the method is itself
machine-checked.  A short Proof Pearl distilling the
computable-fixpoint technique of Theorem~D is submitted as a short
communication alongside this article.

\section{Conclusion and future work}\label{sec:concl}

The Knowledge Recognition Algorithm, made precise, is resolution
over clauses of width at most four plus weakening.  Its \textsc{Unsat}
verdicts are sound, and its runtime is polynomial (Theorems~A and~C).
It is nevertheless not a 3-SAT solver.  The Tseitin contradiction over
$K_{3,3}$ is unsatisfiable, yet the procedure answers \textsc{Sat} on
it (Theorem~B).  No amount of extra computation can repair that
verdict: the formula's resolution width is at least five
(Theorem~D).  Every step of the argument is machine-checked.

\paragraph{Future work.}  Three directions follow directly.
(1)~Formalise the classical completeness theorem for
tautology-pruned resolution, removing the last unformalized step
noted in Appendix~A.  (2)~Generalise Theorem~D from the single
instance $K_{3,3}$ to a parametric family of Tseitin contradictions,
with width bounds derived from treewidth, so that the
computable-fixpoint method applies to whole families rather than
single formulas.  (3)~Abstract the artefact into a reusable,
parameterised library for width-capped resolution --- literals,
width and the clause universe as type-class parameters --- so that
bounded-width prefilters of the kind verified here can be embedded in
larger verified pipelines.

\section*{Availability of Data and Materials}
The complete artefact (source code, stored result files, configuration
snapshots, and the committed generation scripts for every figure and
table) is archived on Zenodo under
DOI 10.5281/zenodo.25099845~\cite{Artifact26} and mirrors the open
repository.  All results can be
regenerated from the artefact with the committed scripts.

\section*{Funding}
This work is an output of a research project implemented as part of the
Basic Research Programme at the National Research University Higher
School of Economics (HSE University).  The computational experiments
used the computing resources of the HSE University Research and
Educational Laboratory of Cloud and Mobile Technologies.

\section*{Declaration on the use of AI tools}
During the preparation of this work, the author used large language
models (DeepSeek, GLM, and Kimi Code) for generating and debugging Rocq
and Python code, creating tests and scripts, and optimising algorithms.
They were also used for language polishing and stylistic refinement of
the manuscript, for LaTeX code debugging, and for literature search,
review, and summarisation.  The author reviewed and edited all outputs
as needed and takes full responsibility for the content of the
published article.

\section*{Declaration of Competing Interest}
The author has no competing interests to declare that are relevant to
the content of this article.

\appendix
\section{Artefact map}\label{app:artefact}

The development comprises the 14 Rocq modules below;
Table~\ref{tab:artefact} maps each module onto the presentation
above.  \texttt{make}
compiles everything (Rocq $\ge$ 9.0, about four minutes);
\texttt{make check} re-verifies that the seven headline theorems are
\emph{Closed under the global context} (no axioms, no
\texttt{Admitted}).

\setcounter{table}{0}
\renewcommand{\thetable}{B.\arabic{table}}

\begin{table}[h]
\caption{The Rocq artefact: one module per row.}\label{tab:artefact}
\centering
\begingroup\footnotesize
\begin{tabular*}{\textwidth}{@{\extracolsep{\fill}}lp{12.0cm}}
\toprule
Module & Contents \\
\midrule
\texttt{Syntax} & literals, clauses, cubes, CNFs; decidable equality, removal and deduplication of literals, canonical form, width; assignments and clause/cube semantics \\
\texttt{Canon} & canonical forms: uniqueness, idempotence, tautology preservation; membership-transfer lemmas \\
\texttt{Deriv} & the resolution system $\mathbf{D}$ and its soundness \\
\texttt{Rules} & the nine rejection rules of the original proposal, each reduced to the two general principles (resolution, weakening) plus semantic interchange of cubes \\
\texttt{Cube} & the cube layer: the resolution-only fragment and the full rejected-cube system; the bridge from raw resolution to cubes \\
\texttt{Closure} & the executable machine: filtered resolvents, sweep, fuel-indexed closure; invariants (duplicate-freeness, width and variable bounds); the verdict function and triple covering; the linear refutation checker \\
\texttt{Kra} & Theorem A: soundness of the \textsc{Unsat} verdict \\
\texttt{Universe} & Theorem C: the closure sits in the universe of clauses of width $\le\mathit{cap}+w_{\max}(F)$; cardinality and step-count bounds \\
\texttt{Bridge} & machine derivability (inductive), raw derivability (inductive) and the dictionary between them; closure monotonicity; the frozen-closure criterion \\
\texttt{K33} & the hand-written $K_{3,3}$ instance (24 clauses, 9 variables); Theorem~B \\
\texttt{Witness} & the explicit 235-step resolution refutation of $K_{3,3}$, accepted by the checker; unsatisfiability of $K_{3,3}$; the \textsc{Sat} verdict at cap 4 \\
\texttt{Bench} & the family study: Tseitin generator, $K_{2,2}/K_{3,3}/K_{3,4}/K_{4,4}$, PHP(3,2) pairwise and n-ary; frozen instances \\
\texttt{LowBound} & Theorem D: the computable-fixpoint width lower bound \\
\texttt{Extract} & OCaml extraction of the checker and the machine (naturals mapped to integers), with build-time smoke tests \\
\bottomrule
\end{tabular*}
\endgroup
\end{table}

\section{Full proofs}\label{app:proofs}

\setcounter{theorem}{0}
\renewcommand{\thetheorem}{A.\arabic{theorem}}
\setcounter{figure}{0}
\renewcommand{\thefigure}{A.\arabic{figure}}

This appendix gives full-detail, self-contained proofs of the results
stated in the main text; the correspondence between each subsection
and the modules of the artefact is given by Appendix~\ref{app:artefact}.
Throughout, $\mathrm{rej}_F(K)$ abbreviates ``the cube $K$ is rejected
by $F$'': no satisfying assignment of $F$ satisfies all literals of
$K$.  Reading a cube as the clause of its negated literals,
$\mathrm{rej}_F(K)$ means $F$ entails that clause.

\subsection{The rule system is resolution}

\begin{observation}
If $\mathrm{rej}_F(p\wedge q\wedge x)$ and
$\mathrm{rej}_F(p\wedge r\wedge\bar x)$, then
$\mathrm{rej}_F(p\wedge q\wedge r)$.
\end{observation}

\begin{proof}
Let $a$ be any satisfying assignment of $F$.  Rejection of the first
cube gives a literal among $p,q,x$ that $a$ falsifies; rejection of
the second gives one among $p,r,\bar x$.  If the falsified literal
lies among $p,q,r$ we are done, since the cube $p\wedge q\wedge r$
then contains a literal falsified by $a$.  The only other possibility
is that $a$ falsifies $x$ in the first cube and $\bar x$ in the
second; but falsifying $\bar x$ means $a(x)=\mathrm{true}$, while
falsifying $x$ means $a(x)=\mathrm{false}$ --- impossible.  Hence
every model of $F$ falsifies $p\wedge q\wedge r$.
\end{proof}

This is exactly binary resolution on the pivot $x$, applied to the
clauses $\overline{p\wedge q\wedge x}=\bar p\vee\bar q\vee\bar x$ and
$\overline{p\wedge r\wedge\bar x}=\bar p\vee\bar r\vee x$: the
resolvent is $\bar p\vee\bar q\vee\bar r$.  Two companion
principles complete the calculus.  \emph{Weakening}: if a cube is
rejected, so is any cube obtained from it by adding literals, since a
larger conjunction is harder to satisfy.  Formally, the clause
$\overline{K'}$ is a subset of $\overline K$ whenever
$K\subseteq K'$.  \emph{Semantic interchange}: cubes satisfied by
exactly the same assignments are interchangeable.  This is how
duplicated literals produced by a derivation are dropped: the cube
$p\wedge q\wedge p\wedge r$ is satisfied by precisely the assignments
satisfying $p\wedge q\wedge r$.

\begin{figure}[h]
\centering
\includegraphics[width=0.66\textwidth]{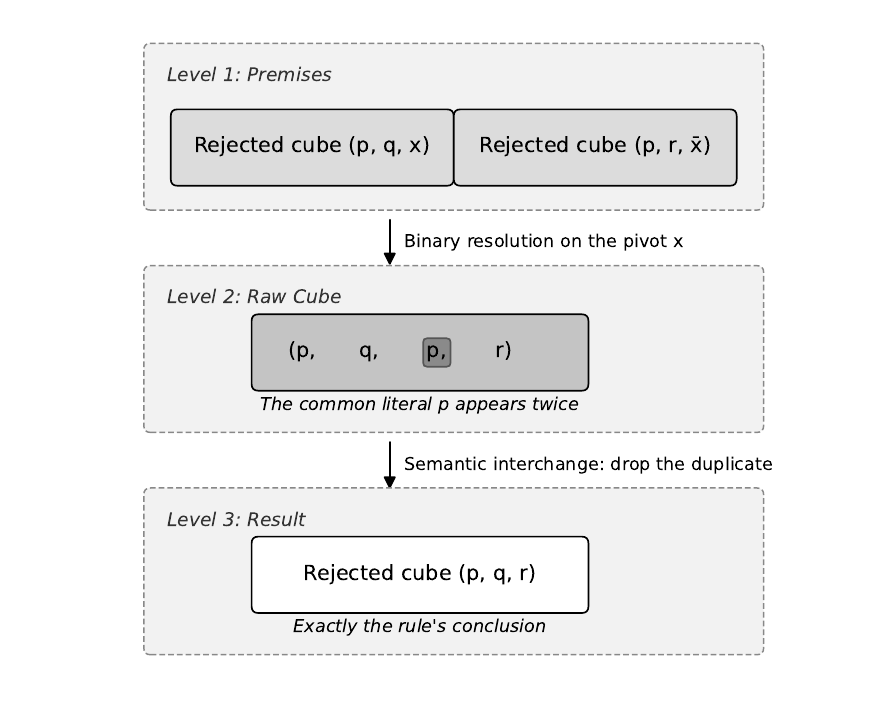}
\caption{The raw cube of the worked example: resolving $(p,q,x)$ and
$(p,r,\bar x)$ on the pivot $x$ concatenates the remainders, so the
common literal $p$ appears twice; semantic interchange removes the
duplicate, leaving exactly the rule's conclusion $(p,q,r)$.}
\label{fig:rawcube}
\end{figure}

\paragraph{Worked transcription of a rule.}
The original text states rule (3-3CID) as: from rejected cubes
$(p,q,x)$ and $(p,r,\bar x)$ derive the rejected cube $(p,q,r)$.  Its
machine-checked transcription proceeds in three steps, each a direct
appeal to a principle above:
(1)~resolve $(p,q,x)$ against $(p,r,\bar x)$ on the pivot $x$; the
resolvent is the raw cube $(p,q,p,r)$ --- binary resolution on clauses
concatenates the remainders, and the common literal $p$ appears twice;
(2)~apply semantic interchange to replace $(p,q,p,r)$ by
$(p,q,r)$;
(3)~conclude $\mathrm{rej}_F(p\wedge q\wedge r)$.
The other eight rules are transcribed the same way
(Figure~\ref{fig:rawcube} shows the raw cube of this example): seven are
single resolutions on the pivot named in the rule --- (2-2CI),
(3-3CII), (2-3CDD), (2-4CIDD), (3-3CID), (3-4CIDI), (4-4CIII) --- and
the remaining two, (1-3I) and (2-3II), are weakenings.  The rule system
is therefore resolution over clauses of width $\le4$ starting from the
input clauses (Observation~\ref{obs:id}).

% Regenerate with: python3 tools/rawcube_fig.py

\subsection{Soundness of derivability}

\begin{lemma}\label{lem:dsound}
If $\mathbf{D}\vdash C$, then every satisfying assignment of $F$
satisfies $C$.  In particular, if $\mathbf{D}\vdash[\,]$ then $F$ is
unsatisfiable.
\end{lemma}

\begin{proof}
Induction on the derivation.  An input clause is satisfied by
hypothesis.  Weakening preserves satisfaction: a clause satisfying a
subset of literals remains satisfied when literals are added.  For
resolution, suppose $a$ satisfies both premises $C_1\cup\{l\}$ and
$C_2\cup\{\bar l\}$ but falsifies the resolvent $C_1\cup C_2$; then
$a$ falsifies every literal of $C_1$ and of $C_2$, so it must get its
satisfaction of the premises from the pivot literals alone, i.e.\
$a(l)=\mathrm{true}$ from the first premise and $a(l)=\mathrm{false}$
from the second --- a contradiction.
\end{proof}

\subsection{The closure is sound}

\begin{lemma}\label{lem:kclosure}
Every clause in the computed closure is derivable in $\mathbf{D}$.
\end{lemma}

\begin{proof}
The closure is built by iterating a sweep over the input, which is
first canonicalised (sorted and deduplicated).  Canonicalisation
preserves derivability: a canonical clause is a subset of the original
input clause, so it is derivable by input plus weakening.  One sweep
walks over the clauses currently present and, for every pair with a
complementary pivot, adds the resolvent provided its width is at most
the cap and it is not a tautology.  Inductively, everything present
before the sweep is derivable; each added resolvent is derivable by
the resolution rule from its two parents, both of which are present
and hence derivable.  An induction on the number of sweeps (each
sweep starts from what the previous one produced) yields the claim.
The same induction carries the hygiene invariants --- absence of
duplicate clauses, and the width and variable-range bounds --- because
the filter only admits resolvents that inherit them from their
parents.
\end{proof}

\subsection{Theorem A: soundness of the \textsc{Unsat} verdict}

\begin{theorem}[A]
$\mathtt{kra}\,F\,\mathit{cap}\,\mathit{fuel}\,n=\mathrm{Unsat}$
implies $F$ is unsatisfiable.
\end{theorem}

\begin{proof}
The verdict is \textsc{Unsat} when some triple of variables
$(v_1,v_2,v_3)$ is \emph{covered}: for all eight combinations
$b_1,b_2,b_3\in\{\mathrm{true},\mathrm{false}\}$ of signs, some clause
of the closure is a subset of the three-literal clause
$\ell(b_1,v_1)\vee\ell(b_2,v_2)\vee\ell(b_3,v_3)$, where $\ell(b,v)$
is $v$ or $\bar v$ according to the sign.  Now take any assignment $a$
and instantiate the signs at $b_i=\lnot a(v_i)$.  The corresponding
three-literal clause is falsified by $a$ by construction: each of its
literals evaluates to false.  The subsuming closure clause, being a
superset, is falsified too.  But by Lemma~\ref{lem:kclosure} that
clause is derivable, and by Lemma~\ref{lem:dsound} every derivable
clause is satisfied by every model of $F$ --- so $a$ cannot be a
model.  Since $a$ was arbitrary, $F$ has no model.
\end{proof}

\subsection{Theorem C: the closure is polynomially small}

\begin{theorem}[C]
If every input literal has variable $<n$, then the number of clauses
in the closure is at most the number of all clauses of width at most
$\mathit{cap}+w_{\max}(F)$ over the $n$ available literals, namely
$\sum_{w\le\mathit{cap}+w_{\max}}\binom{n}{w}2^{w}$.  Consequently the
total number of resolvent generations is bounded by that cardinality
times $(|F|+1)$, which for fixed cap and input widths is polynomial in
$n$.
\end{theorem}

\begin{proof}
The input sits inside the universe: its clauses have width at most
$w_{\max}(F)$ and their variables are $<n$ by hypothesis.  Each
filtered sweep preserves membership in the universe: a resolvent of
two clauses of the universe has width at most the cap (the filter
enforces it) and its literals come from its parents.  The closure is
therefore a set --- the machine stores each clause at most once ---
included in a finite universe, so its cardinality is at most the
universe's cardinality, which is the displayed sum: for each width
$w$, choose the $w$ positions out of $n$ literals and a sign for each.
The generation count follows because each sweep either adds at least
one clause or terminates, and at most one new clause set of cardinality
bounded by the universe can be produced in total; the formal statement
bounds the number of sweep steps by the universe size times $|F|+1$.
\end{proof}

\subsection{Raw and machine derivability coincide}

Two inductive readings of ``derivable within the cap'' are used, and
their equivalence is what lets the closure simulate the calculus.
\emph{Machine derivability} is generated by: (i)~the canonical form of
an input clause; (ii)~the machine resolvent of two machine-derivable
canonical clauses of width $\le\mathit{cap}$, on a pivot present in
one and complemented in the other.  \emph{Raw derivability} keeps the
intermediate resolvent before canonicalisation --- the concatenation
of the two parents with the pivot and its complement removed --- and
requires this raw resolvent to have canonical width $\le\mathit{cap}$
and to be non-tautological.

\begin{lemma}\label{lem:mic}
If all input variables are $<n$ and $C$ is machine-derivable with
width $\le\mathit{cap}$, then $C$ occurs in the closure at some fuel.
\end{lemma}

\begin{proof}
Induction on the machine derivation.  Inputs are present from the
start (fuel 0).  For a resolution step, the two parents occur at
fuels $f_1$ and $f_2$.  Adding fuel only grows the closure (the sweep
never deletes), so both are simultaneously present at fuel $f_1+f_2$.
The sweep at that point admits the resolvent: its width is
$\le\mathit{cap}$ by the side condition, and it is non-tautological
because the machine resolvent of two non-tautological canonical
clauses is the canonical form of a raw resolvent, and canonicalisation
preserves tautology.
\end{proof}

\begin{lemma}\label{lem:dresmachine}
Raw derivability implies machine derivability, and conversely; hence
every raw refutation within the cap puts the empty clause into the
closure at some fuel, and the verdict is then \textsc{Unsat}.
\end{lemma}

\begin{proof}
($\Rightarrow$) By induction on the raw derivation.  The essential
point is that every clause mentioned in a raw derivation is already
canonical (immediate induction: inputs enter canonicalised, and the
derivation carries canonical forms through), so the width side
conditions transfer verbatim, and the canonical form of the raw
resolvent equals the machine resolvent of the canonical parents.
($\Leftarrow$) Conversely, a machine resolvent \emph{is} a raw
resolvent of its canonical parents, since canonicalising a raw
resolvent of canonical clauses yields exactly the machine resolvent;
the two readings are therefore an equivalence within the width bound.
For the final step, a raw refutation is a raw derivation of the empty
clause; by the equivalence and Lemma~\ref{lem:mic} it occurs in the
closure, and the empty clause covers every triple (it is a subset of
every three-literal clause), so the verdict is \textsc{Unsat}.  The
hypotheses $0<n$ and variables $<n$ guarantee that the triple
enumeration is non-empty and that the closure is closed under the
clause universe used in the argument.
\end{proof}

On the semantic side, the same dictionary operates at the level of
cubes.  A derivation of a clause from $F$ corresponds to a derivation
of the negated cube; the resolution-only fragment of that cube system
embeds into the full system; and everything derivable in the full
system is rejected.  This is why ``derivable'' and ``rejected'' are
two faces of the same notion throughout this appendix.

\subsection{The frozen-closure criterion}

\begin{lemma}
If the filtered resolvents of the input are all already members of the
input, then the closure equals the input at every fuel.
\end{lemma}

\begin{proof}
A sweep over a list that already contains all its new resolvents adds
nothing: adding a clause that is already present leaves the list
unchanged, so the sweep is the identity.  An induction on fuel from
the unchanged input gives the equality.  For the Tseitin $K_{3,4}$ and
$K_{4,4}$ inputs the filtered resolvent set of the input is empty (a
finite computation), so their closures equal their inputs and their
\textsc{Sat} verdicts cannot change with more fuel.
\end{proof}

\subsection{The checker, and Theorem B}

\begin{lemma}\label{lem:checker}
A listed refutation --- a sequence of steps, each resolving two
previously available clauses into a non-tautological resolvent, whose
final list contains the empty clause --- certifies that $F$ is
unsatisfiable.
\end{lemma}

\begin{proof}
Induction along the list, maintaining the invariant that every clause
shown so far is derivable.  The base is the canonical input.  A
verified step's resolvent is derivable by the resolution rule from its
two parents (both present by construction of the list), and weakening
covers the passage from the raw resolvent to its canonical form.
The final list contains the empty clause, which is therefore
derivable; Lemma~\ref{lem:dsound} gives unsatisfiability.
\end{proof}

\begin{theorem}[B]
$K_{3,3}$ is unsatisfiable and
$\mathtt{kra}\,K_{3,3}\,4\,200\,9=\mathrm{Sat}$.
\end{theorem}

\begin{proof}
Unsatisfiability: an explicit 235-step refutation of $K_{3,3}$ is
accepted by the checker (a finite computation), and
Lemma~\ref{lem:checker} converts acceptance into unsatisfiability.  The \textsc{Sat} verdict
at the paper's cap 4 is likewise a finite computation; fuel 200 is
ample because the closure reaches its fixpoint after two sweeps ---
see Theorem~D.
\end{proof}

\subsection{Theorem D: the width lower bound}

\begin{theorem}[D]
$K_{3,3}$ admits no tautology-free resolution refutation of width
$\le4$.
\end{theorem}

\begin{proof}
Three finite facts about $K_{3,3}$ are verified by computation inside
the prover.  (i)~The two-sweep closure $D$ --- 384 clauses --- contains
no empty clause.  (ii)~The sweep of $D$ does not grow.  (iii)~The
closure at fuel $f+2$ is the fuel-$f$ construction applied to $D$
(the sweep-composition property, proved by induction on $f$); with
(ii) this means every later closure equals $D$.

Now suppose a raw tautology-free refutation of width $\le4$ existed.
By Lemma~\ref{lem:dresmachine} the empty clause would occur in the
closure at some fuel $f$.  If $f\le2$, monotonicity of the closure
places it inside the fuel-2 closure $D$, contradicting (i).  If
$f>2$, the closure at fuel $f$ equals $D$ by (ii) and (iii) --- the
same contradiction.  Hence the resolution width of $K_{3,3}$ is at
least 5, above the cap.

The tautology-free restriction matches the machine's filter and is
harmless for the lower bound: the parents of an empty resolvent are
never tautological, so pruning tautologies can never create a spurious
empty clause.  What is left unformalized is the classical fact that
pruning tautological resolvents preserves refutation completeness in
general.  Note the logical structure: admitting tautological clauses can
only make refutations easier, so the proved statement is weaker
than an unrestricted width bound precisely by that classical
theorem; a concrete formula exhibiting a gap would contradict the
classical completeness theorem itself.
\end{proof}


\begin{thebibliography}{16}
\bibitem{Tseitin68} G.~S.~Tseitin.  On the complexity of derivation in
propositional calculus.  \emph{Zap. Nauchn. Semin. LOMI} 8, 1968;
English translation in \emph{Automation of Reasoning 2}, Springer,
1983, pp.~466--483.
\bibitem{Robinson65} J.~A.~Robinson.  A machine-oriented logic based on
the resolution principle.  \emph{J. ACM} 12(1), 1965, pp.~23--41.
DOI: 10.1145/321250.321253.
\bibitem{CookReckhow79} S.~A.~Cook, R.~A.~Reckhow.  The relative
efficiency of propositional proof systems.  \emph{J. Symbolic Logic}
44(1), 1979, pp.~36--50.  DOI: 10.2307/2273702.
\bibitem{Haken85} A.~Haken.  The intractability of resolution.
\emph{Theor. Comput. Sci.} 39, 1985, pp.~297--308.
DOI: 10.1016/0304-3975(85)90144-6.
\bibitem{CS88} V.~Chv\'atal, E.~Szemer\'edi.  Many hard examples for
resolution.  \emph{J. ACM} 35(4), 1988, pp.~759--768.
DOI: 10.1145/48014.48016.
\bibitem{BSW99} E.~Ben-Sasson, A.~Wigderson.  Short proofs are narrow ---
resolution made simple.  \emph{J. ACM} 48(2), 2001, pp.~149--169.
DOI: 10.1145/375827.375835.
\bibitem{AR01} M.~Alekhnovich, A.~A.~Razborov.  Resolution is not
automatizable unless W[P] is tractable.  \emph{SIAM J. Comput.}
38(4), 2008, pp.~1347--1363.  DOI: 10.1137/06066850X.
\bibitem{Plaisted86} D.~A.~Plaisted, S.~Greenbaum.  A
structure-preserving clause form translation.  \emph{J. Symbolic
Computation} 2(3), 1986, pp.~293--304.
DOI: 10.1016/S0747-7171(86)80028-1.
\bibitem{Sinz05} C.~Sinz.  Towards an optimal CNF encoding of boolean
cardinality constraints.  In \emph{Principles and Practice of
Constraint Programming (CP 2005)}, LNCS 3709, pp.~827--831.
DOI: 10.1007/11564751\_73.
\bibitem{Biere21} A.~Biere, M.~Heule, H.~van~Maaren, T.~Walsh (eds.).
Handbook of Satisfiability, 2nd edition.  Frontiers in Artificial
Intelligence and Applications 336, IOS Press, 2021.
DOI: 10.3233/FAIA336.
\bibitem{KRA} X.~Han.  Knowledge recognition algorithm enables P=NP.
arXiv:1009.0884, 2010.  DOI: 10.48550/arXiv.1009.0884.
\bibitem{Romanov11} V.~F.~Romanov.  Non-orthodox combinatorial models
based on discordant structures.  arXiv:1011.3944 [v2], revised
January 2011; original November 2010.
\bibitem{Bryant25} H.~Bryant, A.~Lawrence, M.~Seisenberger, A.~Setzer.
Verification of Z3 RUP proofs in Coq/Rocq and Agda.  Software artifact,
\url{https://github.com/HarryBryant99/Verification-of-Z3-RUP-Proofs-in-Coq-Rocq-and-Agda},
2025.
\bibitem{Rocq25} The Rocq Development Team.  The Rocq Prover.
\url{https://rocq-prover.org}, 2025.
\bibitem{Alexandrov26} D.~V.~Alexandrov.  Formal verification of
Romanov's triplet logic: a verified filter for sliding-window 3-CNF
with application to structured formulas.  arXiv:2608.18445, 2026.
DOI: 10.48550/arXiv.2608.18445.
\bibitem{Artifact26} D.~V.~Alexandrov.  Artifact: The Knowledge
Recognition Algorithm as a width-bounded resolution system --- Rocq
formalisation (source code, OCaml extraction, verification scripts).
Zenodo, 2026.  DOI: 10.5281/zenodo.25099845.
\end{thebibliography}
\end{document}